# Supercurrent Confined to Edges in Bulk-Conducting SnTe(111) Films

Xiaoda Liu[1,5], Bomin Zhang[1,5], Hongtao Rong[1,5], Yufei Zhao[1,2,3,5], Zi-Jie Yan[1], Annie G. Wang[1], Zhiyuan Xi[1], Pu Xiao[1], Ke Wang[4], Chao-Xing Liu[1,3], Binghai Yan[1,3], and Cui-Zu Chang[1]

[1] Department of Physics, The Pennsylvania State University, University Park, PA 16802, USA

[2] Department of Condensed Matter Physics, Weizmann Institute of Science, Rehovot 7610001, Israel

[3] Center for Theory of Emergent Quantum Matter, The Pennsylvania State University, University Park, Pennsylvania 16802, USA

[4] Materials Research Institute, The Pennsylvania State University, University Park, PA 16802, USA

[5] These authors contributed equally: Xiaoda Liu, Bomin Zhang, Hongtao Rong, and Yufei Zhao

Corresponding authors: binghai.yan@psu.edu (B. Y.); cxc955@psu.edu (C.-Z. C.).

**Abstract: Topological insulator (TI)-superconductor hybrid structures provide a promising route for exploring topological superconductivity and Majorana physics. However, isolating superconducting edge channels from residual bulk conduction typically requires fine-tuning of the Fermi level into a narrow topological gap. In this work, we use molecular beam epitaxy to grow SnTe(111) films with controlled thicknesses on InP(111)A substrates and fabricate Josephson junction (JJ) devices. JJ devices based on 10-bilayer SnTe(111) films exhibit a supercurrent confined to edges despite a conducting bulk. The supercurrent is carried by two 1D channels that form an intrinsic superconducting quantum interference device. This edge-confined supercurrent is highly resilient to magnetic fields, persisting up to ≈0.8 T out of plane and ≈6 T in plane. Moreover, under an out-of-plane magnetic field, the corresponding supercurrent interference exhibits a skewed current-phase relation and a**

**Josephson diode effect. By combining angle-resolved photoemission spectroscopy, first-principles calculations, and Josephson interferometry, we show that helical edge states persist more than 100 meV away from the charge-neutral point. Despite the coexistence of edge and bulk states, the spin-momentum-locked nature of the helical edge states enables a much longer coherence length than that of the bulk channels, thereby leading to a dominant edge supercurrent. This work establishes a gate-free and magnetic-field-resilient platform for exploring topological superconductivity and Majorana physics over a broad energy window, well exceeding that of previous TI-superconductor hybrid structures.**

**Main text:** Over the past two decades, the search for topological superconductivity (TSC) has been a central focus in condensed matter physics, driven by the prospect of realizing Majorana zero modes (MZMs) (ref.[1]). These non-Abelian quasiparticles offer a promising route towards fault-tolerant topological quantum computation [2]. Extensive efforts have focused on realizing 1D TSC in hybrid superconductor-semiconductor devices, particularly nanowires with strong spin-orbit coupling (SOC) proximitized by conventional *s*-wave superconductors [3-6]. In these systems, however, the TSC phase is not inherited from an intrinsically topological band structure. Instead, it arises from the interplay of SOC, Zeeman splitting, Fermi-level tuning, and superconducting proximity. Together, these ingredients can generate an effectively spinless 1D channel with *p*-wave-like superconductivity. As a result, the TSC phase typically exists only within a limited region of parameter space.

2D topological insulators (TIs) offer an alternative route to realizing 1D TSC (ref.[7]). Unlike semiconducting nanowires, 2D TIs intrinsically host helical 1D edge channels protected by time-reversal symmetry, with spin-momentum locking built directly into the electronic structure [8,9]. These intrinsic helical edge states reduce the need for band-structure engineering to access a TSC regime and offer a key advantage over Rashba-based platforms, where limited SOC can suppress the induced topological gap and enhance sensitivity to disorder [10]. To date, Josephson junction (JJ) devices based on 2D TIs, including HgTe/HgCdTe and InAs/GaSb heterostructures, have demonstrated proximity-induced superconductivity, unconventional interference patterns, and signatures consistent with a nonsinusoidal current-phase relation (CPR) (refs.[11-14]). Despite these advances, it remains debated whether the observations reported in these studies can be attributed to helical edge states [15-17]. In existing 2D TI platforms, accessing helical edge transport requires tuning the Fermi level $E_F$ into a topological gap of several meV (refs.[18-22]). This narrow window constrains the experimental parameter space and makes JJ devices susceptible to spatial $E_F$ fluctuations. As a result, bulk channels often coexist with edge channels in these fabricated JJ devices, even at the charge-neutral point [11-13], obscuring the edge-state contribution. Moreover, localizing MZMs at the ends of the 1D TSC phase in these 2D TI-superconductor hybrid structures requires a Zeeman field, introduced either by an external magnetic field or through the magnetic proximity effect [7,23]. Both approaches suppress, or even quench, the induced superconductivity in the 2D TI layer. To date, edge supercurrent has been established mainly at small magnetic fields below 10 mT (refs.[11-13,24,25]). Therefore, establishing a material platform in which topological edge states dominate the supercurrent over a broad $E_F$ window while remaining robust against magnetic fields is essential for exploring TSC and Majorana physics.

A promising but largely unexplored route is SnTe, whose 3D bulk phase is a topological crystalline insulator (TCI) (ref.[26]). SnTe is predicted to host a 2D TI phase on the (111) surface when thinned to a few bilayers (BLs) (refs.[27,28]). However, synthesizing high-quality SnTe(111) thin films is challenging because SnTe is not layered. Prior attempts to reach the few-BL regime have generally relied on buffer layers such as $Bi_2Te_3$ and $(Bi,Sb)_2Te_3$ (refs.[29,30]). These buffer layers can modify the electronic structure of SnTe(111) through interfacial coupling and obscure transport measurements by introducing additional conduction channels.

In this work, we employ molecular beam epitaxy (MBE) to grow high-quality $d$-BL-thick SnTe(111) films on InP(111)A substrates (Extended Data Figs. 1, 2, and Figs. S1 to S5) and fabricate planar JJ devices (Fig. S7), hereafter denoted as JJ-$d$ devices. For all five JJ devices with $d = 10$, superconducting quantum interference (SQI) patterns reveal a supercurrent confined to edges even in the bulk-conducting regime. We further find that the supercurrent is highly resilient to external magnetic fields, persisting under ≈0.8 T out of plane and ≈6 T in plane. A skewed CPR, accompanied by a Josephson diode effect (JDE), is observed in the intrinsic superconducting quantum interference device (SQUID) formed by the two edge channels. These results demonstrate 1D Cooper-pair transport along the sample edges and provide compelling evidence for high-transparency edge channels in $d = 10$ SnTe films. By combining angle-resolved photoemission spectroscopy (ARPES), first-principles calculations, and SQI measurements, we show that helical edge states persist over a broad energy window of ≈300 meV, extend deep into the bulk valence band (BVB), and remain robust against variations in film thickness and strain. These unusual properties lead to a supercurrent predominantly mediated by edge states, even in the bulk-conducting regime and without precise tuning of $E_F$.

## Predicted helical edge states in SnTe(111) films

SnTe crystallizes in a face-centered cubic structure with space group $Fm\bar{3}m$. Along the (111) direction, triangular lattice atomic layers of Sn and Te are alternately stacked, forming a BL structure with a thickness of ≈0.36 nm (Fig. 1a,b) (refs. [30,31]). On the (111) surface, bulk SnTe hosts four Dirac cones protected by mirror symmetry, including one at the $\bar{\Gamma}$ point and three at the $\bar{M}$ points of the surface Brillouin zone [26,32]. In SnTe(111) films, hybridization between the top and bottom surface states opens gaps at all four Dirac points (Fig. 1c,d). As noted above, this gap opening has been theoretically predicted to drive a crossover from a 3D TCI to a 2D TI (Fig. 1e,f), analogous to the behavior observed in $Bi_2Se_3$-family TIs (ref.[33]). The helical edge states of the 2D TI phase are protected by time-reversal symmetry. Figure 1g shows the calculated electronic structure of a centrosymmetric slab composed of 10 Sn atomic layers and 11 Te atomic layers. Three gaps of ≈42 meV emerge at the $\bar{\mathrm{M}}$ points, while a smaller gap of ≈10 meV appears at the $\bar{\Gamma}$ point. Parity-based analysis reveals a band inversion at $\bar{\Gamma}$, yielding a nontrivial global $\mathbb{Z}_2$ invariant [34]. Therefore, SnTe(111) films are promising platforms for hosting helical edge states.

We first perform ARPES measurements on an MBE-grown SnTe(111) film with $d = 10$. The Fermi-surface map is dominated by a round pocket centered at the $\bar{\Gamma}$ point (labeled $\alpha_1$, Fig. 1i). In addition, elliptical features (labeled $\alpha_2$) are observed at the $\bar{\mathrm{M}}$ points, with their long axes oriented along the $\bar{\mathrm{M}} - \bar{\Gamma} - \bar{\mathrm{M}}$ direction. The $\alpha_1$ and $\alpha_2$ pockets are connected by weak-intensity link-like features (labeled L) along the $\bar{\Gamma} - \bar{\mathrm{M}}$ direction, while the $\alpha_2$ pockets at neighboring $\bar{\mathrm{M}}$ points are connected by weak-intensity curved features (labeled W). Owing to the strong intensity of $\alpha_1$, the L and W features are less visible in the first Brillouin zone but become more pronounced in the second Brillouin zone. These features are consistent with the calculated Fermi surface (Fig. 1h). Figure 1j shows the band dispersion along the $\bar{\mathrm{K}} - \bar{\Gamma} - \bar{\mathrm{K}}$ direction, which also agrees with our calculated band structure. Weak-intensity $\alpha_1$ bands are observed crossing $E_{\mathrm{F}}$, while a higher-intensity band (labeled $\beta_1$) appears at ≈90 meV below $E_{\mathrm{F}}$. Furthermore, we identify that $E_{\mathrm{F}}$ is located ≈140 meV below the bulk gap at the $\bar{\Gamma}$ point (Fig. 1j) and crosses the BVB at the $\bar{\mathrm{M}}$ points (Fig. 1g), indicating bulk-conducting behavior in the as-grown SnTe(111) films with $d = 10$.

We next calculate the edge-state spectrum using a semi-infinite ribbon geometry. Helical edge states are found to reside outside the bulk bands and persist deep into the BVB (Fig. 1k), in contrast to prior studies in which edge states are limited within the bulk gap [27,28]. In the edge band structure, the original $\bar{\Gamma}$ and $\bar{M}$ points overlap at the 1D zone center, closing the bulk gap. Therefore, helical edge states generally coexist with the bulk bands near $E_F$. The edge-state dispersion extends from ≈100 meV below $E_F$ to ≈200 meV above $E_F$ before merging into the bulk bands. This wide energy window provides a robust platform for exploring proximity-induced superconductivity mediated by helical edge states, even with $E_F$ fluctuations and bulk carriers.

## Supercurrent confined to edges in SnTe(111) films

Next, we investigate the transport signatures of the predicted helical edge states in SnTe(111) films using Josephson interferometry. We fabricate five JJ devices based on MBE-grown SnTe(111) films with $d = 10$, denoted JJ-10A to JJ-10E. Figure 2a shows a schematic of the JJ devices, which consist of two Nb electrodes patterned on an MBE-grown SnTe(111) film. All JJ devices studied in this work have a width $W = 2$ μm and a length $L = 50$ nm, except JJ-10D and JJ-10E. JJ-10D has $W = 2$ μm and $L = 200$ nm, whereas JJ-10E has $W = 4$ μm and $L = 100$ nm. An optical image of a representative JJ device is shown in Fig. 2a inset. The Nb electrodes exhibit a superconducting transition temperature $T_{c,Nb} \approx 7.5$ K, and an out-of-plane upper critical magnetic field $H_{c2,Nb} \approx 5$ T (Extended Data Fig. 3). We first focus on the SQI pattern of JJ-10A. Figure 2b shows the differential resistance $\mathrm{d}V/\mathrm{d}I$ as a function of the out-of-plane magnetic field $B_z$ and the dc bias current $I_{dc}$. The critical current $I_c$ is ≈35 nA at $B_z = 0$ T. Here, $I_c$ is defined as the current at which $\mathrm{d}V/\mathrm{d}I$ reaches 50% of the normal-state resistance $R_N$. For a conventional single-slit JJ device, the critical current follows a Fraunhofer pattern, $I_c(B_z) = I_c(0)|(\sin(\pi L_{eff} B_z W/\Phi_0))/(\pi L_{eff} B_z W/\Phi_0)|$, where $L_{eff}$ is the effective junction length and $\Phi_0 = h/2\mathrm{e}$ is the magnetic flux quantum, leading to a rapid suppression of the side-lobe amplitudes with increasing $B_z$ (Fig. S8a,b) (ref.[35]). In contrast, both the central and side lobes in JJ-10A exhibit comparable peak values of $I_c \approx 35$ nA. The central-lobe width is nearly identical to that of the side lobes (Fig. 2b). These features are consistent with an interference pattern arising from two spatially separated superconducting channels (Fig. S8e,f).

Figure 2c shows the supercurrent density profile $J_s(x)$ extracted using the Dynes-Fulton method [36]. We define the junction center at $x = 0$, with the junction area from $x = -1$ μm to $x = 1$ μm. The extracted $J_s(x)$ is clearly edge-dominated, exhibiting two pronounced peaks near $x = \pm 1$ μm. Figure 2d shows $\mathrm{d}V/\mathrm{d}I$ as a function of $I_{dc}$ measured under $B_z$ from 0 mT to 500 mT. As $B_z$ increases, $I_c$ is gradually suppressed, and the normal-to-superconducting transition peaks become less pronounced, accompanied by the emergence of a finite zero-bias resistance. A clear superconducting dip persists up to $B_z = 500$ mT for JJ-10A and JJ-10C, and to even larger $B_z = 700$ mT for JJ-10B (Figs. 2d and Extended Data Fig. 4a,b), demonstrating that proximity-induced superconductivity in SnTe(111) films with $d = 10$ is robust against $B_z$.

Figure 2e shows a color map of $\mathrm{d}V/\mathrm{d}I$ for JJ-10B as a function of $I_{dc}$ and $B_z$, with $B_z$ swept from -5 mT to 700 mT. Pronounced supercurrent oscillations persist up to 700 mT. This exceptional magnetic-field resilience provides strong evidence for robust 1D Cooper-pair transport channels along the edges of the $d = 10$ SnTe(111) film [37]. Moreover, we observe the coexistence of a SQUID-like modulation with a period $\Delta B_{\mathrm{SQUID}} \approx 1$ mT and a Fraunhofer-like modulation with a much larger period $\Delta B_{\mathrm{Fraunhofer}} \approx 160$ mT. Such coexistence is usually observed in SQUID devices composed of two separate JJ devices [38,39]. The SQUID-like modulation amplitude is suppressed at $B_z = 160 \pm 20$ mT and $520 \pm 30$ mT, while the centers of the first and second side lobes of the Fraunhofer-like modulation occur at $B_z = 330 \pm 20$ mT and $600 \pm 20$ mT, respectively. Based on these values, we estimate the effective edge channel width as $W_{\mathrm{edge}} = W\Delta B_{\mathrm{SQUID}}/\Delta B_{\mathrm{Fraunhofer}} \approx 13$ nm. Figure 2f shows the calculated edge-state probability density $|\psi(x')|^2$ for a semi-infinite ribbon with a width of $\approx 140$ nm, evaluated at the experimental $E_F$. $|\psi(x')|^2$ can be fitted with an exponential equation, yielding a penetration depth of ≈16 nm, in good agreement with $W_{\text{edge}} \approx 13$ nm determined in our experiments. The 1D nature of the supercurrent in JJ-10A is further supported by its robustness against in-plane magnetic fields, with $I_c$ persisting up to ≈6 T (Extended Data Fig. 5).

## Skewed CPR and JDE in SnTe(111) films

Figure 3a shows the $dV/dI - I_{dc}$ curves of JJ-10A measured over 20 mK $\leq T \leq$ 700 mK. The zero-bias $dV/dI$ vanishes for $T \leq 200$ mK, and then gradually increases for $T > 200$ mK. At $T = 700$ mK, $dV/dI$ reaches ≈600 Ω, slightly below $R_N = 750$ Ω. Figure 3b shows the $T$-dependent $I_c$ curve, which exhibits a convex shape and saturates for $T \leq 200$ mK, indicating that JJ-10A is in the short-junction regime [40-44]. Similar behavior is observed in JJ-10B, JJ-10C, and JJ-11 (Extended Data Fig. 6). In the short-junction regime, $I_c$ does not exhibit an exponential $T$ dependence before saturating at low $T$, in contrast to the long-junction regime, where $I_c$ increases exponentially upon cooling (Extended Data Fig. 7) [43,45]. In the short-junction limit, the supercurrent is given by [42-44,46]

$$I(T, \phi) \propto \frac{e\Delta \sin \phi}{R_N \sqrt{1 - \tau \sin^2(\phi/2)}} \tanh\left(\frac{\Delta}{2k_B T} \sqrt{1 - \tau \sin^2(\phi/2)}\right) \tag{1}$$

where $\tau$ is the transmission coefficient, and $\phi$ is the superconducting phase difference across the JJ. For a given $T$, $I_c$ is obtained by maximizing Eq. 1 with respect to $\phi$. Fitting the $I_c$-$T$ curve yields $\tau = 0.805 \pm 0.027$, suggesting highly transparent edge transport channels. Figure 3c shows the CPRs calculated at $T = 0$ for different values of $\tau$. With increasing junction transparency from the low-transparency limit ($\tau \ll 1$) to the fully transparent limit ($\tau = 1$), the CPR evolves from a sinusoidal form $I(\phi) \propto \sin(\phi)$ to a skewed form that approaches $I(\phi) \propto \sin(\phi/2)$ (ref.[44]).

The observed short-junction behavior in JJ-10A indicates that the supercurrent is carried by edge channels with a coherence length much longer than the junction length $L = 50$ nm. JJ-10D, with $L$ = 200 nm, also follows the short-junction model (Extended Data Fig. 8e), consistent with $\xi_{\mathrm{edge}} \gg 200$ nm. In contrast, the bulk coherence length estimated from our normal-state transport measurements using the Usadel equation [40,47], is only $\xi_{\mathrm{bulk}} = 23.8 \pm 0.2$ nm (Fig. S4), which would place the bulk transport channel in the long-junction regime. Therefore, the observed short-junction behavior cannot be explained by diffusive bulk states alone and instead reflects highly phase-coherent edge channels, consistent with the predicted helical edge states. In JJ-10A, $R_{\mathrm{N}} = 750\ \Omega$, which is much smaller than $h/2e^2 = 12.9\ \mathrm{k}\Omega$, the value expected for two ballistic 1D channels. This indicates conducting bulk channels in the $d = 10$ SnTe(111) film, consistent with our ARPES measurements (Fig. 1i,j). Although normal-state transport reflects contributions from all electronic states at $E_{\mathrm{F}}$, including both bulk and edge states, the supercurrent in JJ devices can be dominated by the channels with the longest coherence length. Our first-principles calculations show that helical edge states coexist with bulk states at $E_{\mathrm{F}}$ and span a broad energy window. These results explain how an edge-confined supercurrent can emerge without precise $E_{\mathrm{F}}$ tuning, in stark contrast to previously studied 2D TI-based JJ devices [11-13], where the edge supercurrent is expected only within a narrow topological gap.

To further strengthen the connection between the edge-confined supercurrent and the 1D helical edge states, we probe the CPR of JJ-10A using SQI measurements. Prior studies have employed SQUID configurations to reveal skewed CPRs in TI-based JJ devices [48-50]. As noted above, JJ-10A can be viewed as an intrinsic SQUID composed of two parallel JJ devices localized at opposite edges. Figure 3d shows a color map of $\mathrm{d}V/\mathrm{d}I$ for JJ-10A measured over $-1.5\ \mathrm{mT} \leq B_z \leq 1.5\ \mathrm{mT}$, with $I_{\mathrm{c}}$ indicated by white lines. We find that $I_{\mathrm{c}}^{+}$ and $|I_{\mathrm{c}}^{-}|$ are unequal for most $B_z$, leading to a JDE (Fig. 3e). The diode efficiency $\eta = (I_{\mathrm{c}}^{+} - |I_{\mathrm{c}}^{-}|)/(I_{\mathrm{c}}^{+} + |I_{\mathrm{c}}^{-}|)$ varies from $\approx -10\%$ at $B_z = -0.5$ mT, to $\approx 0$ at $B_z = 0$ mT, and to $\approx 10\%$ at $B_z = 0.5$ mT, with an oscillation period of $\approx 2$ mT (Fig. 3f), matching that of the SQI pattern. The JDE has been theoretically predicted in inversion-symmetry-breaking topological materials [51]. In our devices, the SnTe(111) surface belongs to the noncentrosymmetric $C_{3v}$ point group and therefore lacks inversion symmetry. Within this framework, inversion-symmetry breaking renders the helical modes at opposite edges inequivalent, while a finite $B_z$ breaks time-reversal symmetry and introduces a phase difference between the two edge channels. When the edge-channel CPRs contain higher-order harmonics, interference between the two channels can produce $I_c^+ \neq |I_c^-|$. Therefore, the observed JDE provides evidence for a skewed edge-channel CPR, consistent with coherent transport through helical edge states. Prior studies have reported edge-dominated Josephson interference and the JDE in inversion-symmetry-breaking topological materials [50,52]. In our experiments, the JDE is also observed in JJ-10B, JJ-10C, and JJ-10D (Extended Data Fig. 8b,c and Extended Data Fig. 9).

## Evolution from edge- to bulk-dominated supercurrent

To investigate the $d$ dependence of the SQI patterns, we fabricate a series of JJ devices on SnTe(111) films with different $d$ (Fig. 4). As $d$ increases from 11 to 40, $R_N$ decreases from ≈230 Ω to ≈7 Ω, while $I_c$ at $B_z = 0$ mT increases from ≈150 nA to ≈12 μA. For JJ-11, the SQI pattern exhibits SQUID-like interference (Fig. 4a), similar to that observed in the five JJ-10 devices (Fig. 2b and Extended Data Figs. 4c,e, 8a,f), indicating an edge-dominated supercurrent in JJ-11. For JJ-13 and JJ-15, the SQI patterns show Fraunhofer-like interference with a finite SQUID-like component (Fig. 4b,c), suggesting the coexistence of bulk and edge supercurrents (Fig. S8c,d). In contrast, for JJ-40, the SQI pattern exhibits a conventional Fraunhofer pattern, with a central lobe approximately twice as wide as the side lobes (Fig. 4d), indicating a bulk-dominated supercurrent. Two-channel fits [36] yield edge-current fractions of ≈73%, 37%, 24%, and 7% for JJ-11, JJ-13, JJ-15, and JJ-40, respectively, consistent with a systematic crossover from edge- to bulk-dominated supercurrent as $d$ increases (Fig. S9). We further investigate the evolution of the SQI patterns under in-plane magnetic fields for JJ-13, JJ-15, and JJ-40 (Extended Data Fig. 10). Both JJ-13 and JJ-15 show an increased edge contribution with increasing in-plane magnetic field, whereas JJ-40 remains bulk-dominated over the entire magnetic field range. These results establish film thickness $d$ and the in-plane magnetic field as effective tuning parameters for controlling the relative contributions of edge and bulk supercurrent transport.

To better understand the $d$-dependent behavior observed in our JJ devices, we perform ARPES measurements on SnTe(111) films with the same $d$ as those used in the JJ devices. The band dispersions of SnTe(111) films with $d = 11$, 13, 15, and 40 are measured along the $\bar{\mathrm{K}} - \bar{\Gamma} - \bar{\mathrm{K}}$ direction (Fig. 4e-h) and the $\bar{\mathrm{K}} - \bar{\mathrm{M}} - \bar{\mathrm{K}}$ direction (Fig. 4i-l). For $d = 11$, only the relatively weak band $\alpha_1$ crosses $E_\mathrm{F}$ at the $\bar{\Gamma}$ point, while the $\beta_1$ band lies $\approx 70$ meV below $E_\mathrm{F}$ (Fig. 4e). At the $\bar{\mathrm{M}}$ point, only the $\alpha_2$ band crosses $E_\mathrm{F}$, with the $\beta_2$ band located at $\approx 180$ meV below $E_\mathrm{F}$ (Fig. 4i), similar to the Fermi surface features observed in the $d = 10$ SnTe(111) film (Fig. 1i,j). As $d$ increases, all bands shift upward towards $E_\mathrm{F}$. For $d = 13$, at the $\bar{\Gamma}$ point, only the $\alpha_1$ band crosses $E_\mathrm{F}$, while the $\beta_1$ band is located at $\approx 50$ meV below $E_\mathrm{F}$ (Fig. 4f). At the $\bar{\mathrm{M}}$ point, besides the $\alpha_2$ band crossing $E_\mathrm{F}$, the top of the $\beta_2$ band also reaches $E_\mathrm{F}$ (Fig. 4j). For $d = 15$, both the $\alpha_1$ and $\beta_1$ bands cross $E_\mathrm{F}$ at the $\bar{\Gamma}$ point (Fig. 4g), while both $\alpha_2$ and $\beta_2$ bands cross $E_\mathrm{F}$ at the $\bar{\mathrm{M}}$ point (Fig. 4k). For $d = 40$, both $\beta_1$ and $\beta_2$ bands have shifted above $E_\mathrm{F}$, and more bands (labeled $\mathrm{B}_1$ and $\mathrm{B}_2$) cross $E_\mathrm{F}$ at the $\bar{\Gamma}$ and $\bar{\mathrm{M}}$ points (Fig. 4h,l). These results establish a clear $d$-driven evolution of the band structure, in which more bulk bands cross $E_\mathrm{F}$ with increasing $d$, consistent with corresponding SQI patterns observed in JJ devices (Fig. 4a-d).

## Discussion and outlook

Finally, we discuss the nature of the edge states responsible for the observed edge supercurrent in SnTe(111) JJ devices. For $d \geq 10$, the band gap of SnTe(111) becomes small, and the lattice mismatch of ≈7% between SnTe(111) and InP(111)A introduces strain that can substantially affect the band topology (Extended Data Fig. 1 and Figs. S1, S3). Under 1.5% compressive strain, the $d = 10$ SnTe(111) film is driven into a 2D TI phase, whereas under 0.5% compressive strain it remains a trivial insulator (Fig. 5a-d). However, near the experimental $E_F$, which is ≈140 meV below the charge-neutral point, a pair of helical edge states persists regardless of the 2D topological invariant. These edge modes remain localized near the sample edges, and the helical nature is consistent with counterpropagating spin polarizations (Fig. 5b,d). We note that helical edge states are closely related to, but not limited to, the 2D TI phase, indicating their robustness against strain variations. Therefore, we interpret the observed edge supercurrent in SnTe(111) films with $d = 10$ and 11 as being consistent with the helical edge states that extend beyond the topological gap. Their long coherence length, likely enhanced by spin-momentum locking, allows these edge states to dominate superconducting transport and explains the persistence of edge supercurrent even in bulk-conducting SnTe(111) films. Nevertheless, Josephson interferometry does not directly probe the spin texture, and a sufficiently clean trivial edge channel may also exhibit a long coherence length and high transmission. Therefore, distinguishing between these scenarios will require further experiments, such as spin-sensitive interferometry, to probe edge-state helicity more directly [53,54].

SnTe(111) films provide an alternative platform for exploring MZMs in the bulk-conducting regime. While normal-state transport reflects contributions from electronic states across the entire Brillouin zone, supercurrent transport can be dominated by the most phase-coherent channels. When the coherence lengths of different channels differ substantially, the supercurrent can be selectively carried by helical edge states, even in the presence of bulk states. In our MBE-grown SnTe(111) films on InP(111)A, the bulk carriers are in the diffusive transport regime due to their low mobility $\mu \approx 18.8$ $cm^2/(V \cdot s)$ (Fig. S4). In contrast, the edge states are protected against backscattering and remain highly phase coherent. Using Josephson interferometry, we demonstrate that the supercurrent in $d = 10$ SnTe(111) films is predominantly carried by edge channels, which we attribute to the strong contrast in coherence length between diffusive bulk states and helical edge states. Therefore, our results establish a gate-free realization of edge-confined superconductivity in bulk-conducting SnTe(111) films. By relaxing the requirements for precise $E_F$ tuning, MBE-grown SnTe(111) films broaden the experimental parameter space for exploring MZMs and provide a promising route towards scalable topological quantum computation.

To summarize, we use MBE to grow high-quality SnTe(111) films on InP(111)A substrates and fabricate a series of planar JJ devices. In bulk-conducting SnTe(111) films with $d = 10$ and 11, we observe supercurrent confined to the sample edges. This edge-confined supercurrent persists under high magnetic fields and shows a skewed CPR, consistent with highly coherent, transparent 1D Cooper-pair transport. Combined with ARPES measurements and first-principles calculations, our results show that robust helical edge states can exist in SnTe(111) thin films over a broad energy window. The demonstration of edge-confined supercurrent in the bulk-conducting regime, with robustness against high magnetic fields, establishes SnTe(111) films as a compelling platform for exploring TSC and Majorana physics.

# Methods

## MBE growth

All SnTe films used in this work are grown on InP(111)A substrates in a commercial MBE chamber (Omicron Lab 10) with a base vacuum better than $2 \times 10^{-10}$ mbar. Before SnTe growth, the InP(111)A substrates are outgassed at ≈500 °C for 30 minutes to remove surface oxides, then held at ≈400 °C under a Te flux for 5 minutes. High-purity Sn (99.999%) and Te (99.9999%) are evaporated from Knudsen effusion cells to grow the SnTe films. During MBE growth, the InP(111)A substrate is maintained at ≈400 °C, and the Te/Sn flux ratio is set to be greater than 5. The growth rate is ≈0.6 BL per minute. The MBE growth is monitored by in situ reflection high-energy electron diffraction (RHEED) patterns, where the high crystalline quality is confirmed by the streaky and sharp “1×1” patterns (Extended Data Fig. 1).

## Nanofabrication of the JJ devices

All planar JJ devices are fabricated on our MBE-grown SnTe(111) films using electron-beam lithography (EBL). The electron-beam energy is 100 keV. To prevent contamination and degradation under ambient conditions, the SnTe(111) films are coated with PMMA 950 A3 resist immediately after removal from the MBE chamber. The SnTe(111) films with the resist are first baked at 180 °C for 3 minutes. Next, the Nb electrode patterns are defined using EBL and developed for 1 minute in MIBK/IPA (1:3). Before metal deposition, the exposed contact regions are cleaned by in situ Ar plasma etching to remove residual resist and surface oxide, while the junction area remains protected by PMMA. Without breaking vacuum, a 2-nm-thick Ti adhesion layer is deposited directly onto the SnTe(111) surface, followed by a 40-nm-thick Nb layer, both by magnetron sputtering. After lift-off, a second EBL step using PMMA 950 A6 is performed to define the device mesa. The unprotected SnTe(111) film is then removed by Ar plasma milling, while the junction and electrode areas remain protected. Unless otherwise stated, the junctions have a width $W = 2$ μm and a length $L = 50$ nm.

## Electrical transport measurements

Electrical transport measurements are conducted in a dilution refrigerator (Bluefors LD250, 10

mK, 9-1-1 T). The contacts for electrical transport measurements are made by pressing indium spheres on Nb electrodes. Standard low-frequency lock-in techniques are employed using ac excitation currents in the nanoampere range. A dc bias current $I_{\mathrm{dc}}$ is applied using either a Yokogawa GS200 or a Keithley 6221 source meter. Depending on the desired $I$-$V$ range, $I_{\mathrm{dc}}$ is swept in increments $\Delta I_{\mathrm{dc}}$ ranging from 1 nA to 50 nA. For two- and three-terminal measurements, the differential resistance $\mathrm{d}V/\mathrm{d}I$ is corrected by subtracting the series resistance $R_{\mathrm{in}}$ from the RC filters in our dilution refrigerator. More transport results are shown in Figs. S9 to S11. All transport measurements are performed at $T = 20$ mK unless otherwise mentioned.

## ARPES measurements

In situ ARPES measurements are performed using a Scienta DA30L analyzer in a chamber with a vacuum better than $5 \times 10^{-11}$ mbar. A helium discharge lamp (He-$I_{\alpha}$, $h\nu = 21.218$ eV) is used as the light source. The energy and angular resolutions are approximately 10 meV and 0.1°, respectively. All ARPES measurements are performed at $T = 20$ K. More ARPES spectra are shown in Fig. S12.

## Scanning transmission electron microscopy (STEM) measurements

STEM samples are prepared using a focused ion beam (FIB) lift-out technique with an FEI Helios 660. An amorphous carbon layer is first deposited over the region of interest to protect the sample during FIB processing. The specimens are then thinned to electron transparency using Ga ions at 30 kV, followed by a stepwise reduction to 2 kV to minimize ion-beam-induced damage. The local microstructures of the cross-sectional specimens are examined using an FEI Titan3 G2 double-aberration-corrected microscope operated at 300 kV. STEM images are acquired using a high-angle annular dark-field detector with a collection angle of 52-253 mrad. Energy-dispersive X-ray spectroscopy (EDS) elemental maps are obtained in STEM mode using a Super-X EDS system.

## X-ray diffraction (XRD) measurements

High-resolution XRD measurements are performed at room temperature using a Malvern Panalytical X’Pert$^3$ Materials Research Diffractometer with Cu-$K_{\alpha_1}$ radiation (wavelength $\lambda$ = 1.5406 Å). Symmetric $\theta$–$2\theta$ scans, rocking curves, and reciprocal-space maps are collected to characterize the crystal orientation, crystalline quality, and strain state of the SnTe(111) films.

## First-principles calculations

First-principles calculations are performed using the Vienna Ab initio Simulation Package (VASP) with the projector-augmented wave (PAW) method [55]. The exchange-correlation functional is treated within the generalized gradient approximation (GGA) parameterized by Perdew-Burke-Ernzerhof (PBE) [56]. Brillouin zone integrations are performed using a $12\times12\times1$ $\Gamma$-centered $k$-point mesh. The dangling bonds of the Te-terminated surface are passivated by hydrogen atoms [57], and the positions of surface atoms are fully relaxed with fixed lattice constants until the residual force is less than 0.01 eV/Å. Maximally localized Wannier functions for Sn-*p*, Te-*p*, and H-*s* orbitals are constructed using the Wannier90 package [58]. Helical edge states are calculated using the recursive Green’s function method for a semi-infinite ribbon implemented in the WannierTools package [59].

**Acknowledgments:** We thank Y. M. Xie and N. Samarth for helpful discussions, and A. Richardella for technical assistance. This work is primarily supported by the ONR award (N000142412133), including MBE growth and electrical transport measurements. ARPES measurements are supported by the NSF-supported 2DCC MIP facility (DMR-2039351). Sample characterization is supported by the NSF grant (DMR-2241327) and the ARO award (W911NF2210159). Theoretical calculations are supported by the Penn State MRSEC for Nanoscale Science (DMR-2011839). CZC acknowledges the support from the Gordon and Betty Moore Foundation’s EPiQS Initiative (GBMF9063 to C.-Z. C).

**Author contributions:** CZC conceived and supervised the experiment. XL, BZ, AGW, and ZX fabricated all JJ devices and performed electrical transport measurements. ZJY and PX performed MBE growth. XL, HR, and ZJY performed the atomic force microscopy and XRD measurements. HR performed ARPES measurements. KW performed STEM measurements. YZ, CXL, and BY provided theoretical support. XL, BZ, HR, YZ, and CZC analyzed the data and wrote the manuscript with input from all authors.

**Competing interests:** The authors declare no competing financial interests.

**Data availability:** The data that support the findings of this article are openly available at Zenodo (https://doi.org/10.5281/zenodo.17604179).

**Figures and figure captions:**

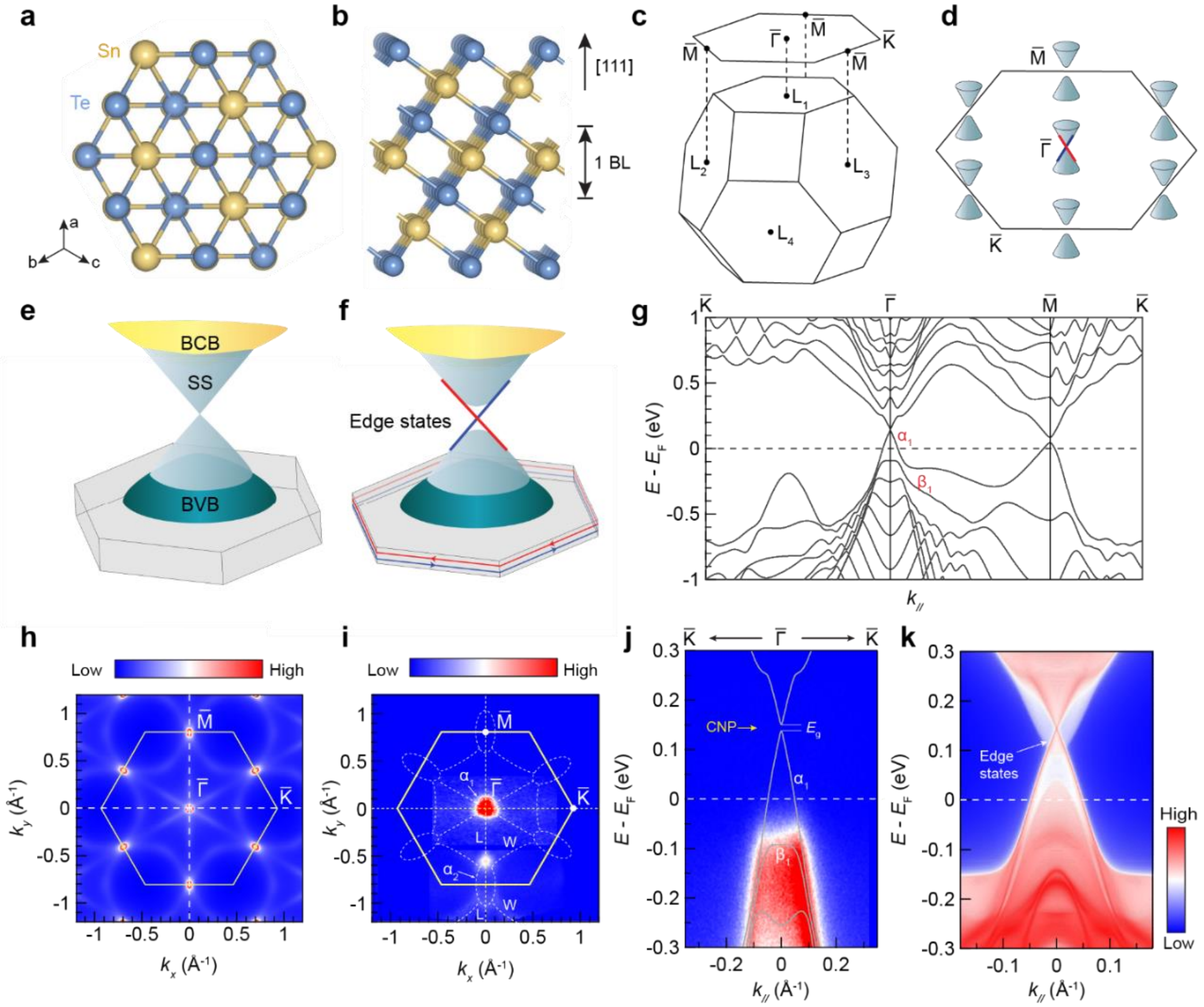

**Fig. 1| Formation of helical edge states in SnTe(111) films.** **a, b,** Top (**a**) and side (**b**) views of the SnTe(111) crystal structure. **c,** 3D Brillouin zone of bulk SnTe and its projected 2D Brillouin zone on the (111) surface. **d,** 2D TI phase in SnTe(111) films, featuring helical edge states at the $\bar{\Gamma}$ point. **e, f,** $d$-driven crossover from the TCI phase (**e**) to the 2D TI phase (**f**) in SnTe(111) films. BCB: bulk conduction bands; BVB: bulk valence bands; SS: surface states. **g-i,** Calculated electronic band structure (**g**), calculated Fermi surface (**h**), and measured Fermi surface map (**i**) of a SnTe(111) film with $d = 10$. The Fermi surface map is obtained by integrating the spectral weight within an energy window of [-50, 50] meV near $E_F$. **j,** Band dispersion along the $\bar{K} - \bar{\Gamma} - \bar{K}$ direction for a SnTe(111) film with $d = 10$, overlaid with the corresponding calculated bands. The arrow marks the charge-neutral point (CNP), and the two horizontal lines indicate the hybridization gap $E_g$. **k,** Calculated edge-resolved spectral function over the same energy ranges as in (**j**).

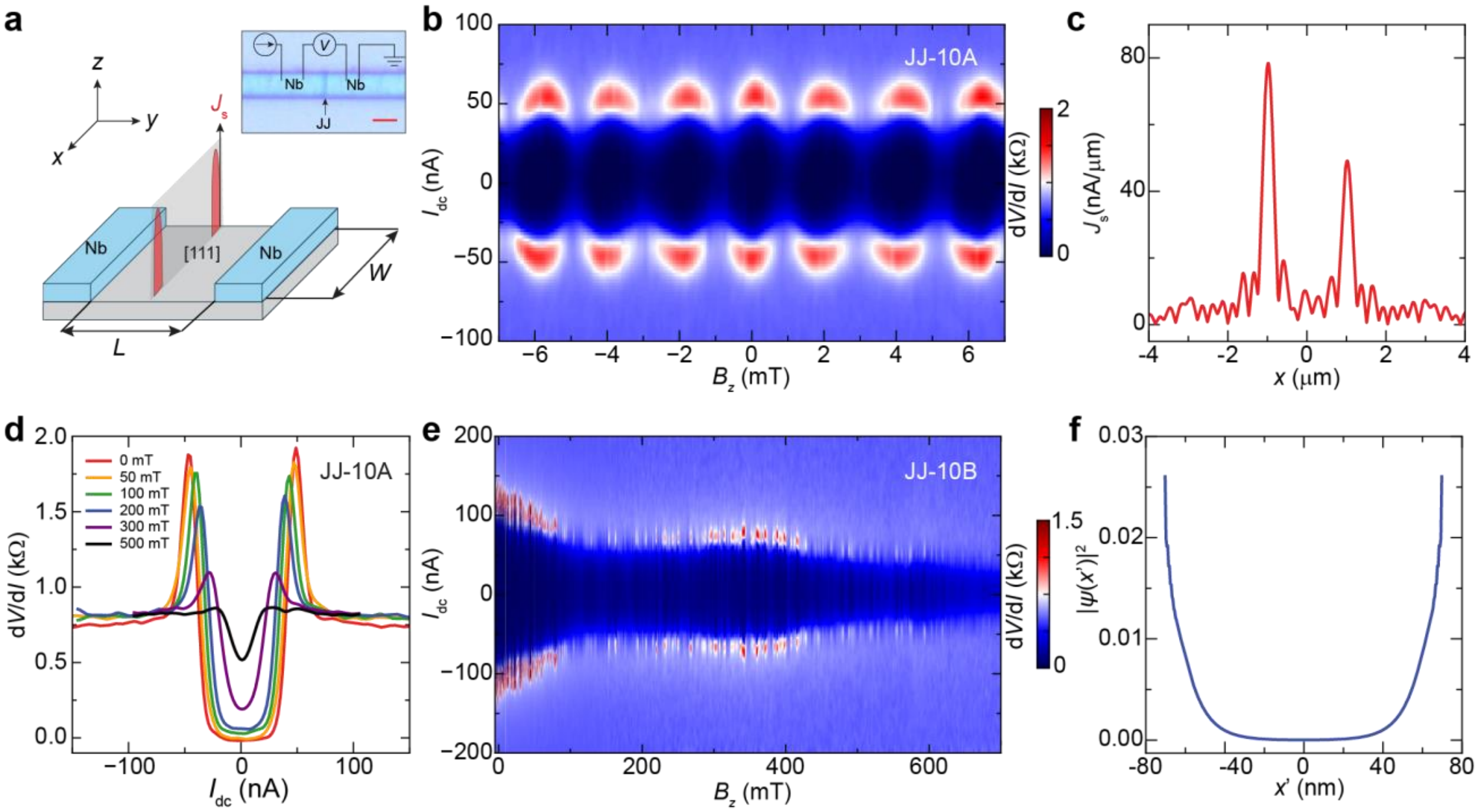

**Fig. 2| Edge-confined supercurrent in SnTe(111) films with $d = 10$. a,** Schematic of the JJ device fabricated on an MBE-grown SnTe(111) film. Inset: Optical image of the JJ device (scale bar: 2 μm). **b,** Color plot of the differential resistance $\mathrm{d}V/\mathrm{d}I$ as a function of $I_{\mathrm{dc}}$ and $B_z$ for JJ-10A. **c,** Spatial distribution of the supercurrent density $J_{\mathrm{s}}$, extracted from the interference pattern in (**b**). **d,** $I_{\mathrm{dc}}$-dependent $\mathrm{d}V/\mathrm{d}I$ curves measured at different $B_z$ for JJ-10A. **e,** Color plot of $\mathrm{d}V/\mathrm{d}I$ as a function of $I_{\mathrm{dc}}$ and $B_z$ for JJ-10B, with $B_z$ swept up to 700 mT. **f,** Calculated spatial distribution of the edge-state probability density $|\psi(x')|^2$ at the experimental $E_{\mathrm{F}}$ determined by ARPES measurements. A semi-infinite ribbon with a width of ≈140 nm is used in (**f**), which is sufficiently wide to ensure that the edge states on opposite sides are effectively decoupled.

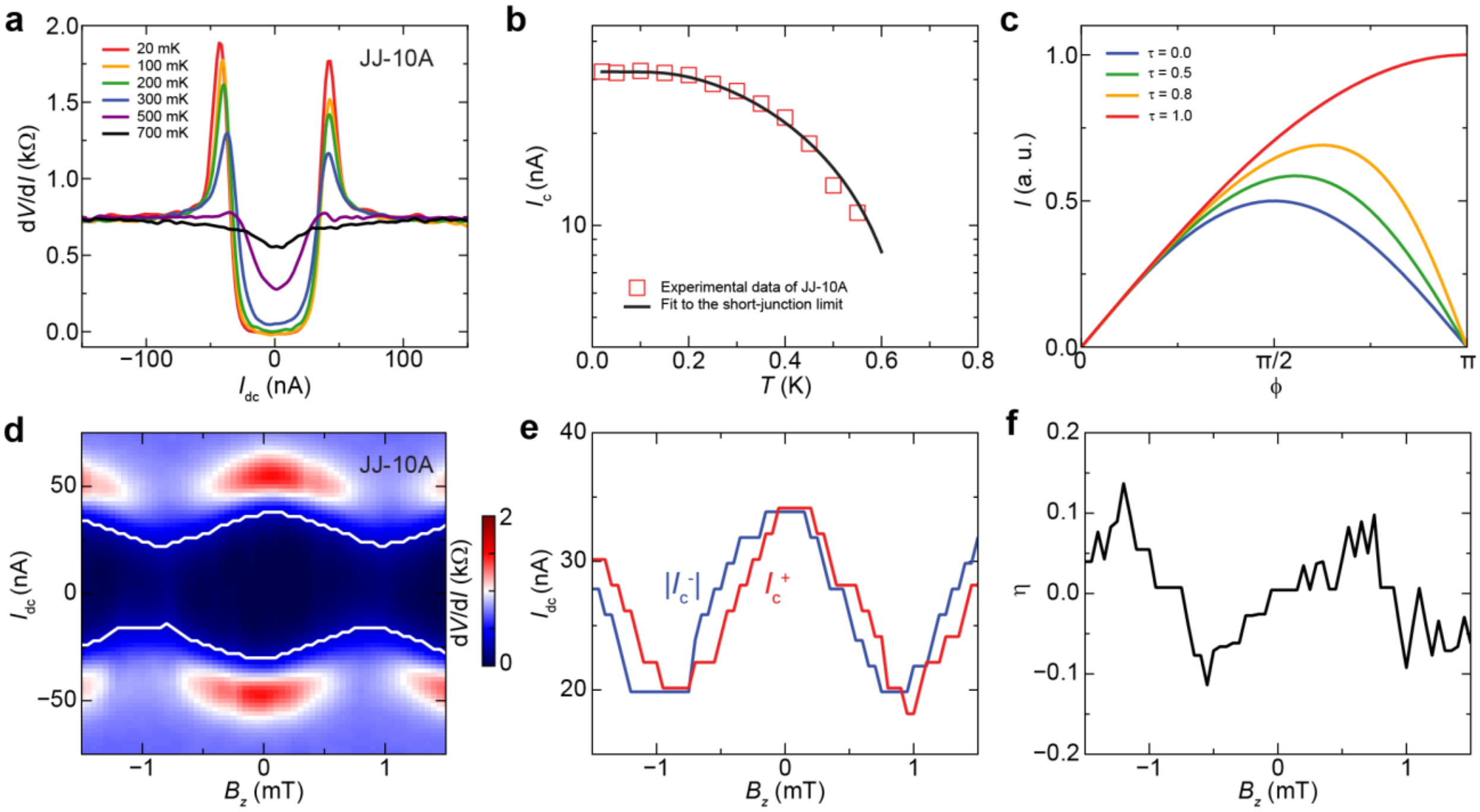

**Fig. 3| Skewed CPR and JDE in SnTe(111) films with $d$ = 10 (JJ-10A).** **a,** $I_{dc}$-dependent $dV/dI$ curves measured at different $T$. **b,** $T$ dependence of $I_c$. The black curve is a fit based on Eq. 1, yielding a transmission coefficient $\tau = 0.805 \pm 0.027$. **c,** Calculated CPRs with different $\tau$, based on Eq. 1. **d,** Color plot of $\mathrm{d}V/\mathrm{d}I$ over $-1.5\ \mathrm{mT} \le B_z \le 1.5\ \mathrm{mT}$. The extracted $I_c$ values are highlighted by white lines. **e,** $B_z$ dependence of $I_c^+$ (red) and $|I_c^-|$ (blue). **f,** $B_z$ dependence of the Josephson diode efficiency $\eta$.

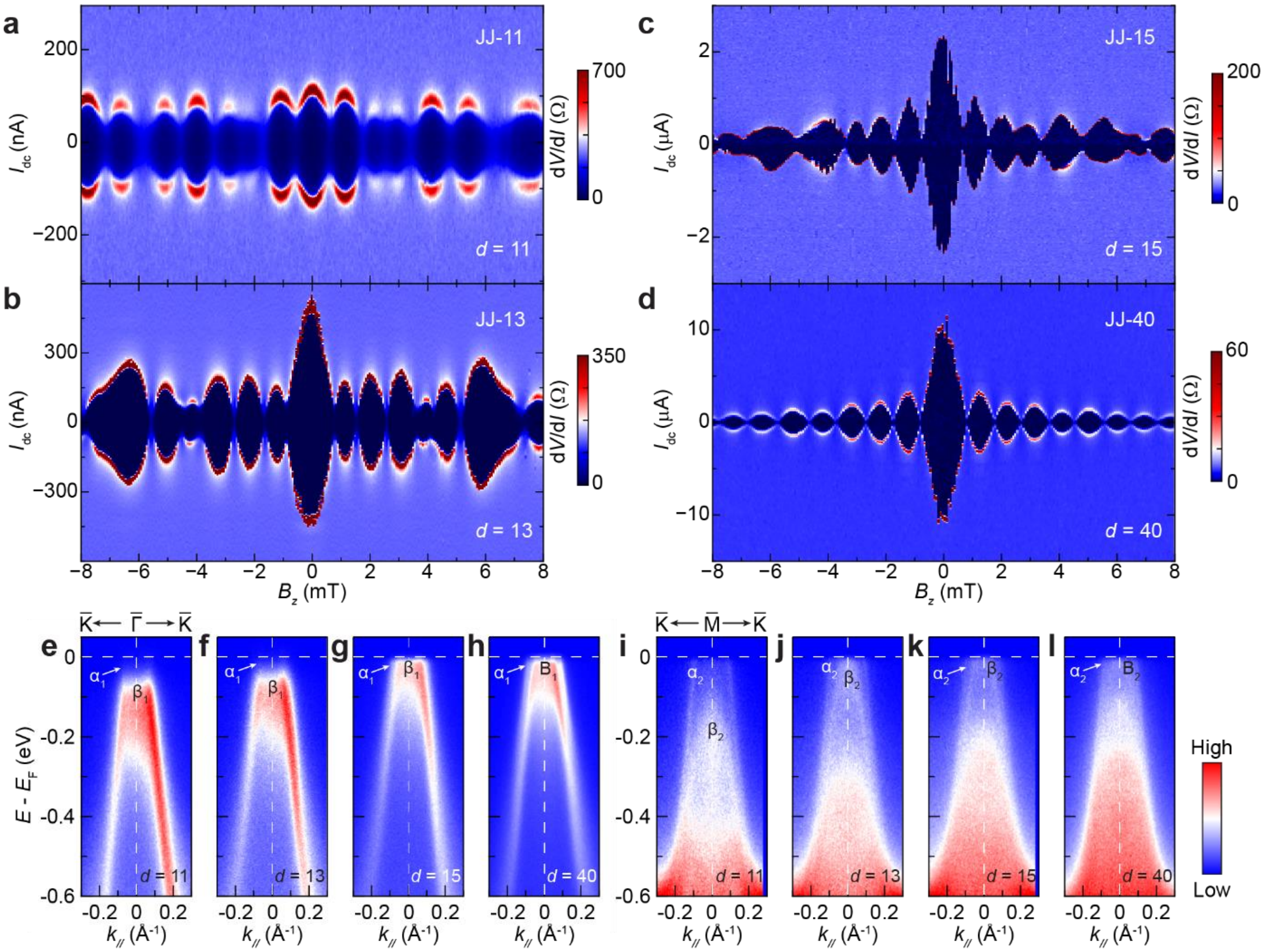

**Fig. 4| Evolution from edge- to bulk-dominated supercurrent in SnTe(111) films.** **a-d,** Color plots of $dV/dI$ as a function of $I_{dc}$ and $B_z$ for SnTe(111) films with $d = 11$ (**a**), $d = 13$ (**b**), $d = 15$ (**c**), and $d = 40$ (**d**). **e-h,** ARPES band dispersions of SnTe(111) films with $d = 11$ (**e**), $d = 13$ (**f**), $d = 15$ (**g**), and $d = 40$ (**h**) along the $\overline{K} - \overline{\Gamma} - \overline{K}$ direction. **i-l,** Same as (**e-h**), but along the $\overline{K} - \overline{M} - \overline{K}$ direction.

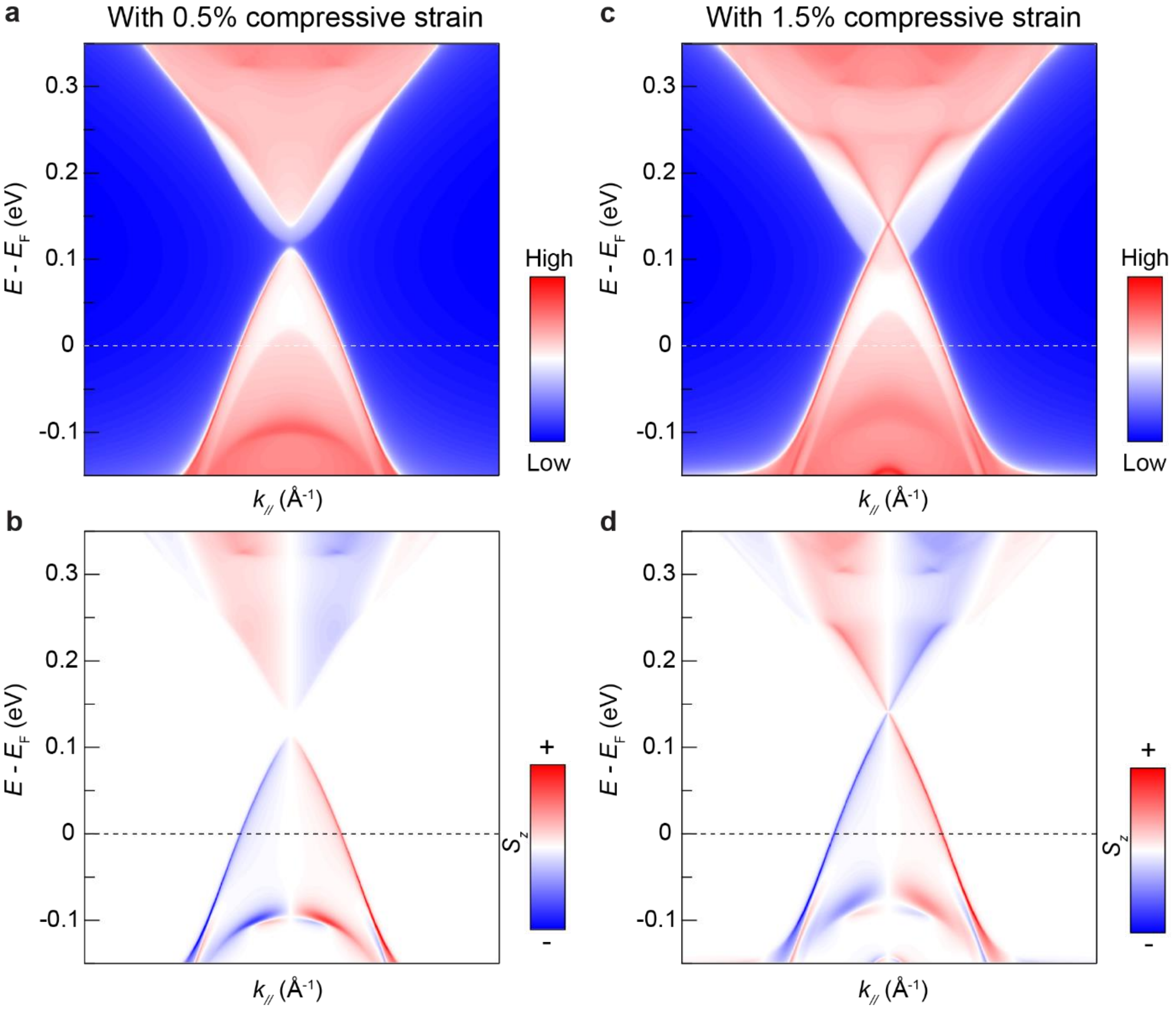

**Fig. 5| Robust helical edge states in SnTe(111) films with $d$ = 10.** **a, b,** Calculated edge-state dispersion (**a**) and corresponding spin projection $S_z$ (**b**) for a SnTe film under 0.5% compressive strain (i.e., $a_1 = 0.995a$). **c, d,** Same as (**a**) and (**b**), but for a SnTe film under 1.5% compressive strain (i.e., $a_2 = 0.985a$). The opposite spin polarization of the counterpropagating edge modes is preserved in both cases, demonstrating the robustness of the helical edge states against strain.

# Extended Data Figures:

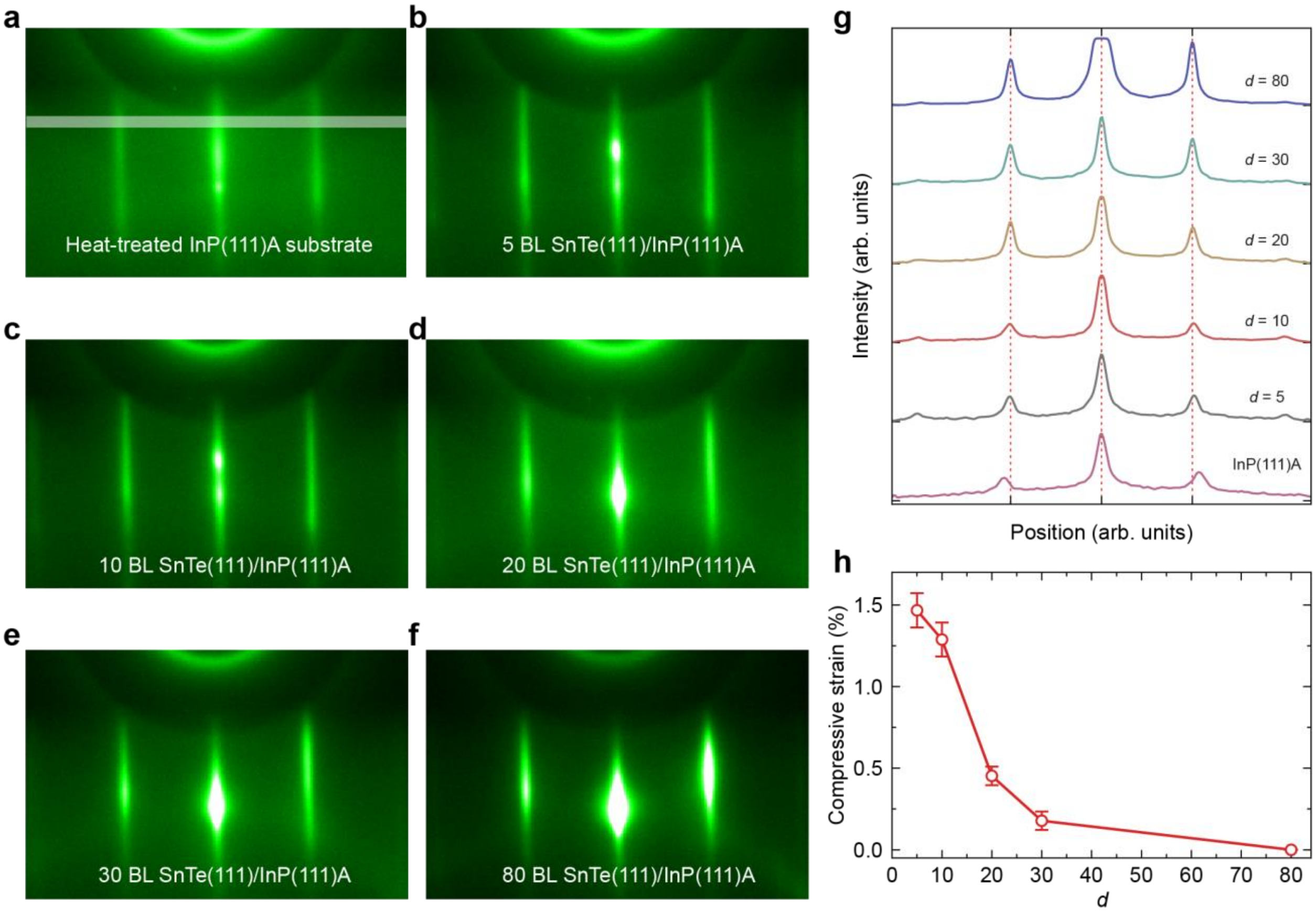

**Extended Data Fig. 1| RHEED patterns of the InP(111)A substrate and SnTe(111) films with varying $d$. a-f,** RHEED patterns of the InP(111)A substrate (**a**) and SnTe(111) films with $d = 5$ (**b**), $d = 10$ (**c**), $d = 20$ (**d**), $d = 30$ (**e**), and $d = 80$ (**f**). **g,** Line-intensity profiles across the RHEED streaks, taken along the direction indicated in (**a**). The red dashed lines in (**g**) mark the peak positions for the $d = 80$ SnTe(111) film. **h,** Compressive strain as a function of $d$, calculated using the $d = 80$ SnTe(111) film as the fully relaxed reference. Because RHEED is surface-sensitive, the extracted strain values primarily reflect the near-surface region of our MBE-grown SnTe(111) films.

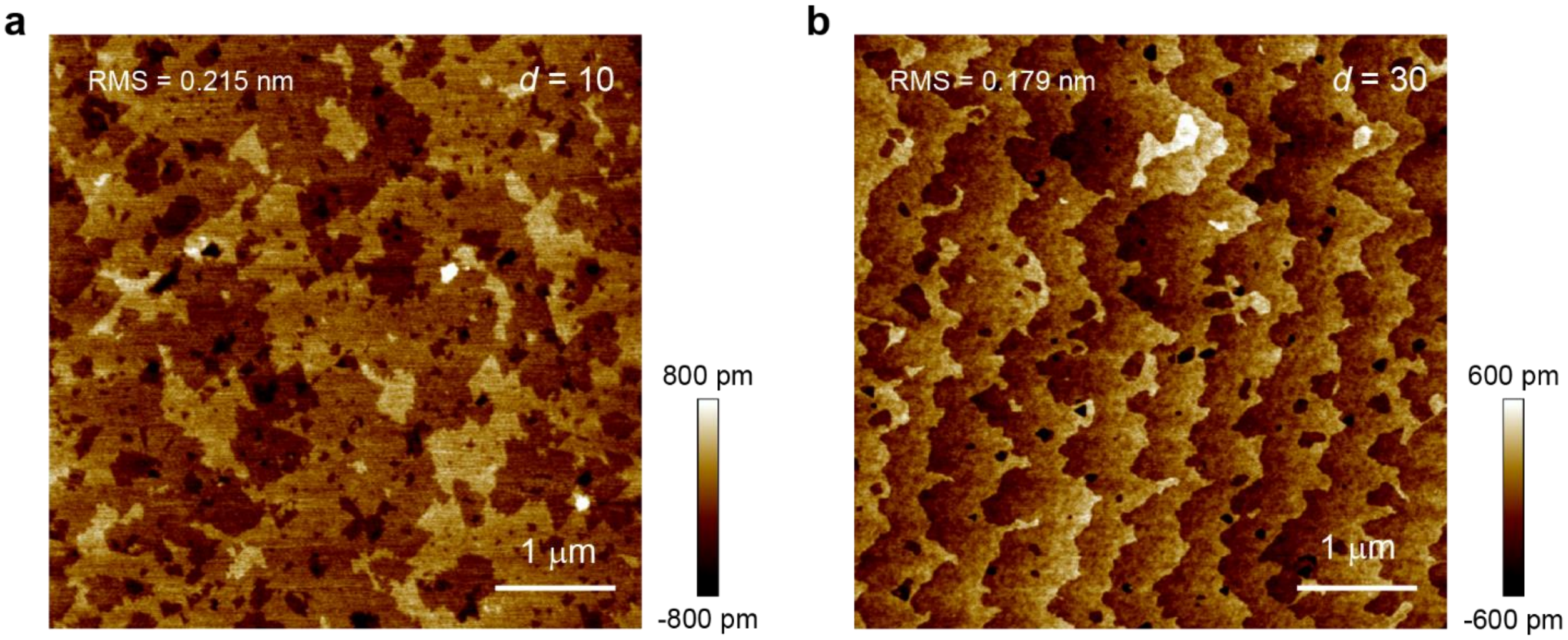

**Extended Data Fig. 2| AFM images of SnTe(111) films. a, b,** AFM images of films with $d = 10$ (**a**) and $d = 30$ (**b**), each acquired over areas of $5 \times 5\ \mu m^2$. The corresponding RMS surface roughness values are ≈0.215 nm and ≈0.179 nm, respectively.

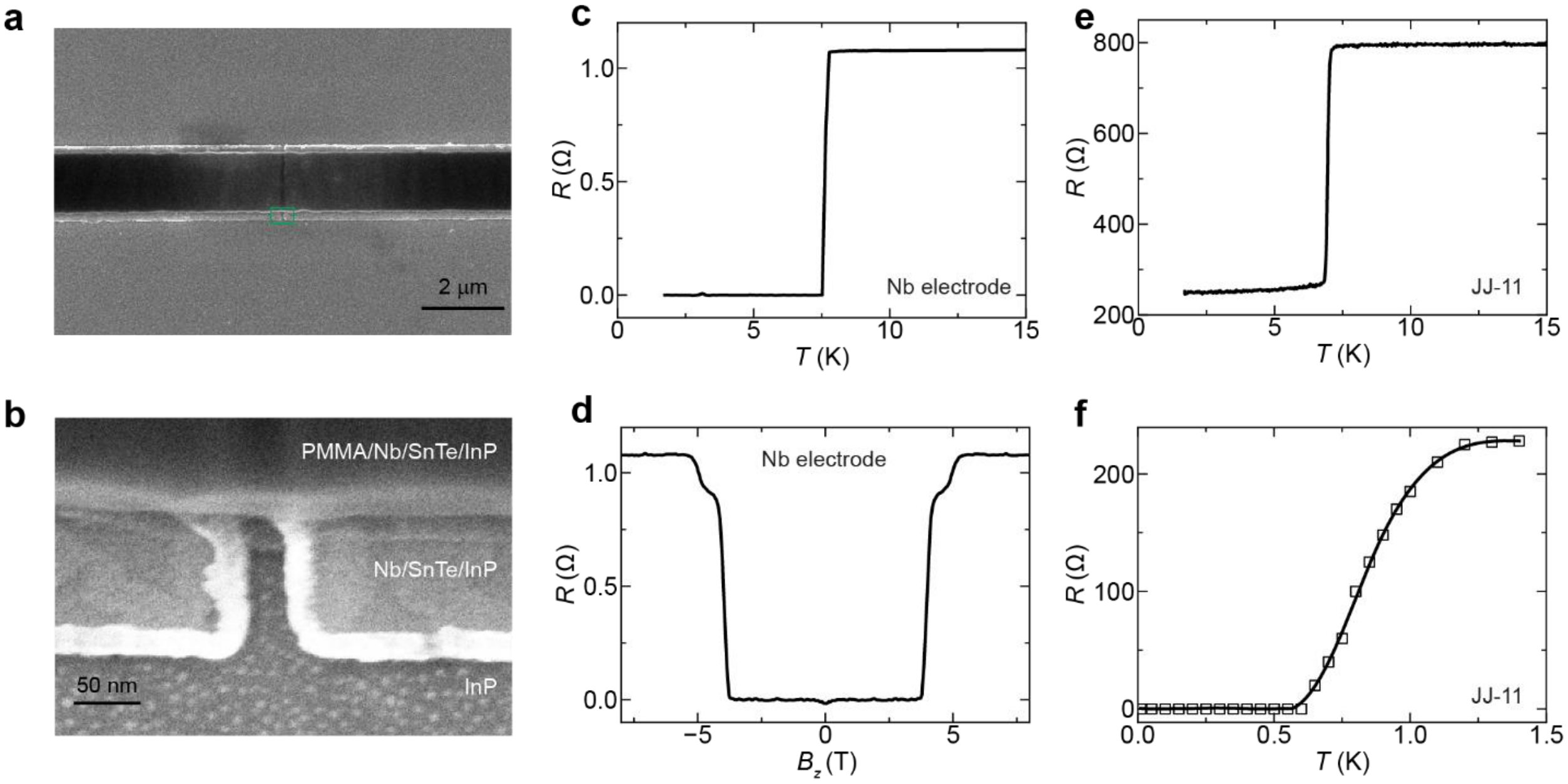

**Extended Data Fig. 3| Characterization of the JJ devices fabricated on MBE-grown SnTe(111) films.** **a,** SEM image of a representative JJ device. After deposition of the Nb electrodes, the SnTe(111) film is selectively etched by argon plasma milling, leaving only the junction and electrode regions. The junction region is protected by a PMMA resist mask. **b,** Enlarged SEM image of the area highlighted by a green box in (**a**). **c, d,** $R$-$T$ (**c**) and $R$-$B_z$ (**d**) curves of a Nb electrode. **e, f,** $R$-$T$ curves of the JJ-11 device. The curve in (**e**) is measured in a PPMS, whereas the curve in (**f**) is measured in a dilution refrigerator.

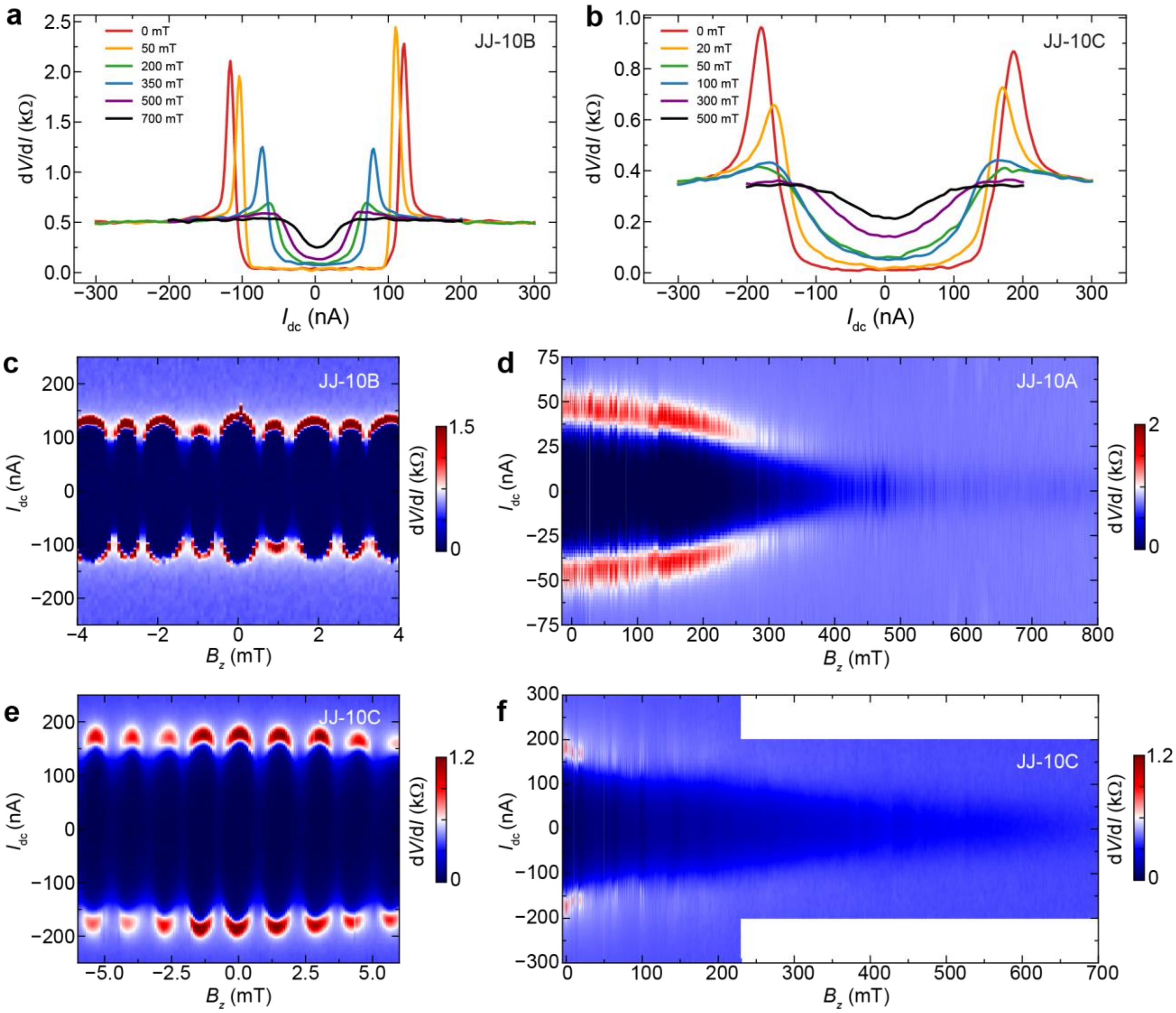

**Extended Data Fig. 4| Edge-confined supercurrent in two more JJ-10 devices.** **a, b,** $I_{dc}$-dependent $dV/dI$ curves measured at different $B_z$ for JJ-10B (**a**) and JJ-10C (**b**). **c,** Color plot of the differential resistance $dV/dI$ as a function of $I_{dc}$ and $B_z$ for JJ-10B. **d,** Color plot of $dV/dI$ as a function of $I_{dc}$ and $B_z$ for JJ-10A, with $B_z$ swept up to 800 mT. **e,** Color plot of $dV/dI$ as a function of $I_{dc}$ and $B_z$ for JJ-10C. **f,** Same as (**e**), but $B_z$ swept up to 700 mT.

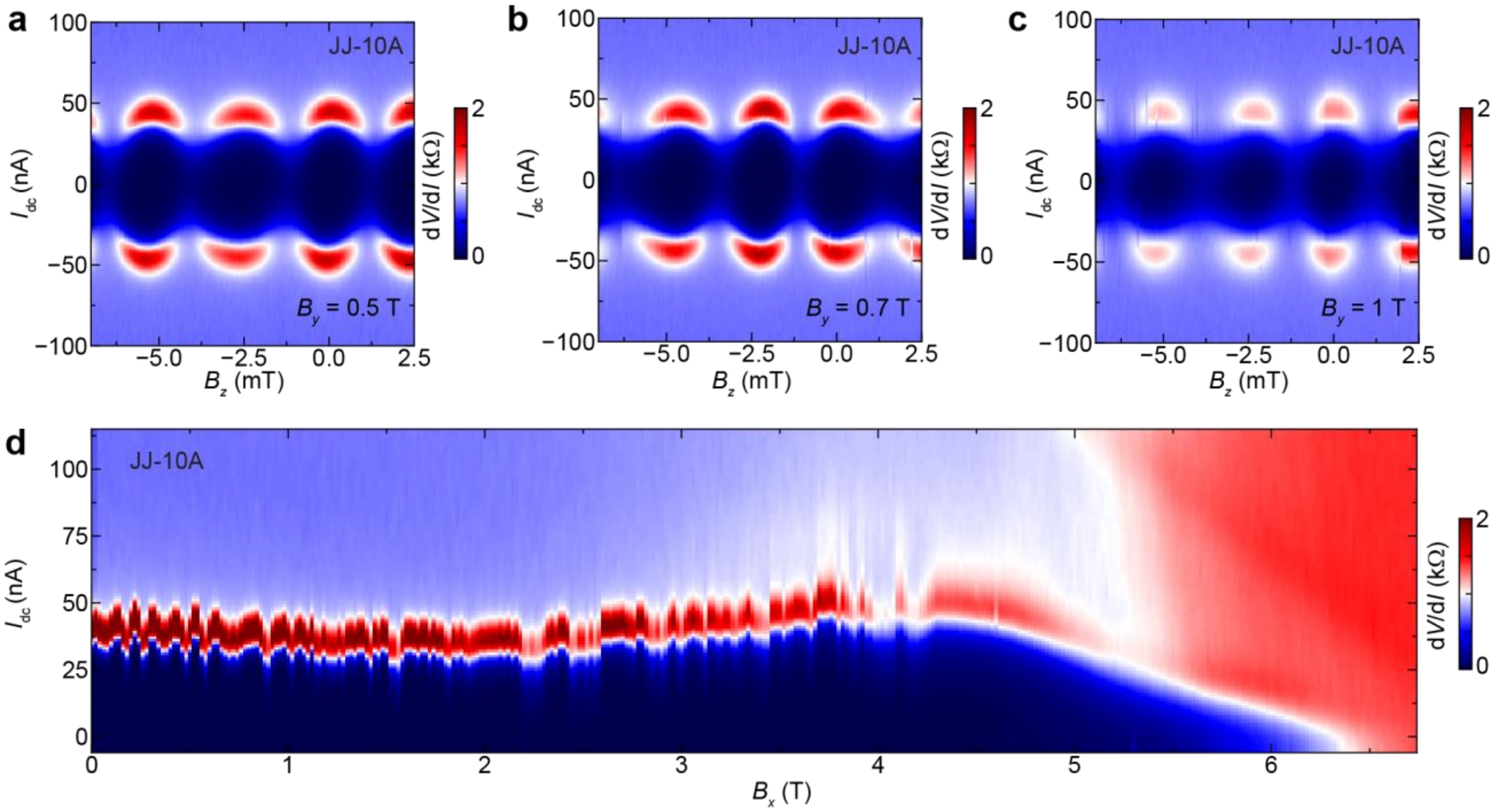

**Extended Data Fig. 5| Resilience of JJ-10A against in-plane magnetic fields. a-c,** Color plots of $\mathrm{d}V/\mathrm{d}I$ as a function of $I_{\mathrm{dc}}$ and $B_z$ for JJ-10A under an in-plane magnetic field $B_y = 0.5$ T (**a**), $B_y = 0.7$ T (**b**), and $B_y = 1.0$ T (**c**). **d,** Color plot of $\mathrm{d}V/\mathrm{d}I$ as a function of $I_{\mathrm{dc}}$ and $B_x$ for JJ-10A under $B_y = 0$ T and $B_z = 0$ T. The modulation of $I_{\mathrm{c}}$ is attributed to a small out-of-plane component of $B_x$.

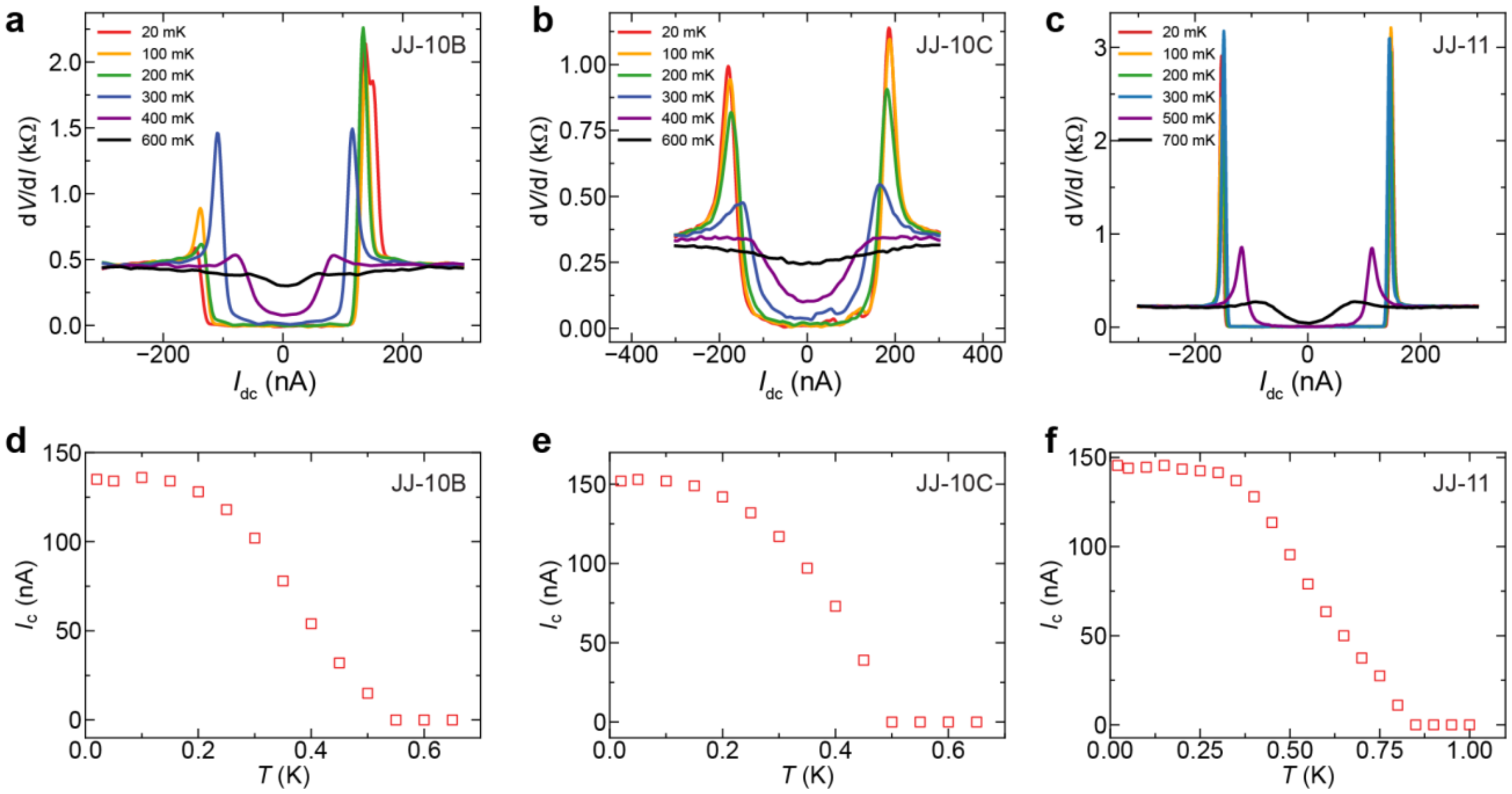

**Extended Data Fig. 6| $T$-dependent $I_c$ for JJ-10B, JJ-10C, and JJ-11. a-c,** $I_{dc}$-dependent $dV/dI$ curves measured under different $T$ for JJ-10B (**a**), JJ-10C (**b**), and JJ-11 (**c**). **d-f,** $T$ dependence of $I_c$ for JJ-10B (**d**), JJ-10C (**e**), and JJ-11 (**f**).

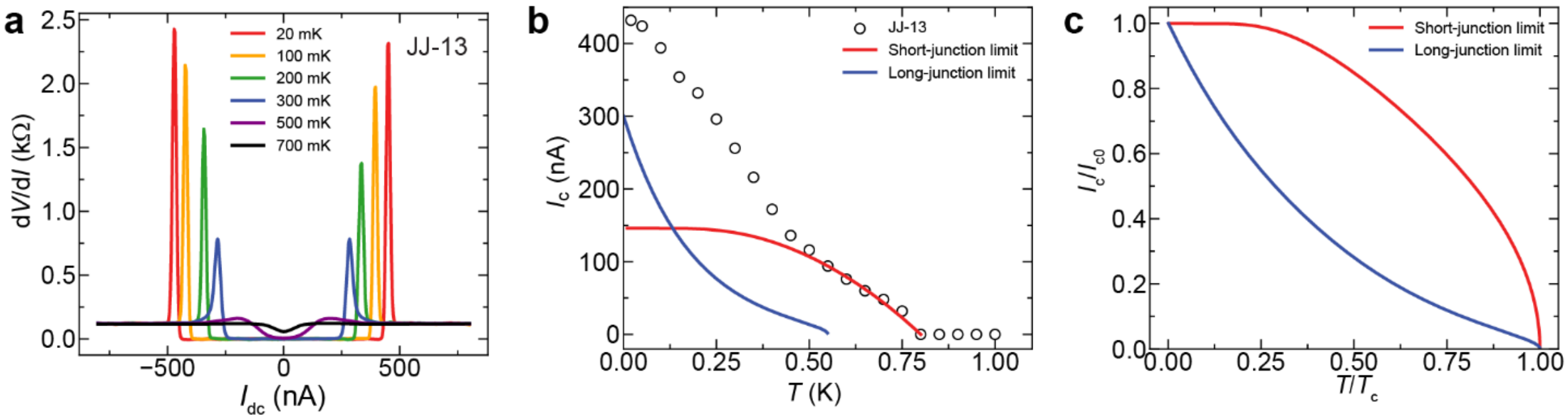

**Extended Data Fig. 7| $T$-dependent $I_c$ for JJ-13. a,** $I_{dc}$-dependent $dV/dI$ curves measured at different $T$. **b,** $T$ dependence of $I_c$. The $I_c$-$T$ curve shows an upturn at ≈500 mK. The red line is a fit based on the short-junction limit, obtained from data at $T \geq 500$ mK. The blue line represents the long-junction limit with $T_c = 550$ mK. **c,** Comparison between the short- and long-junction limits.

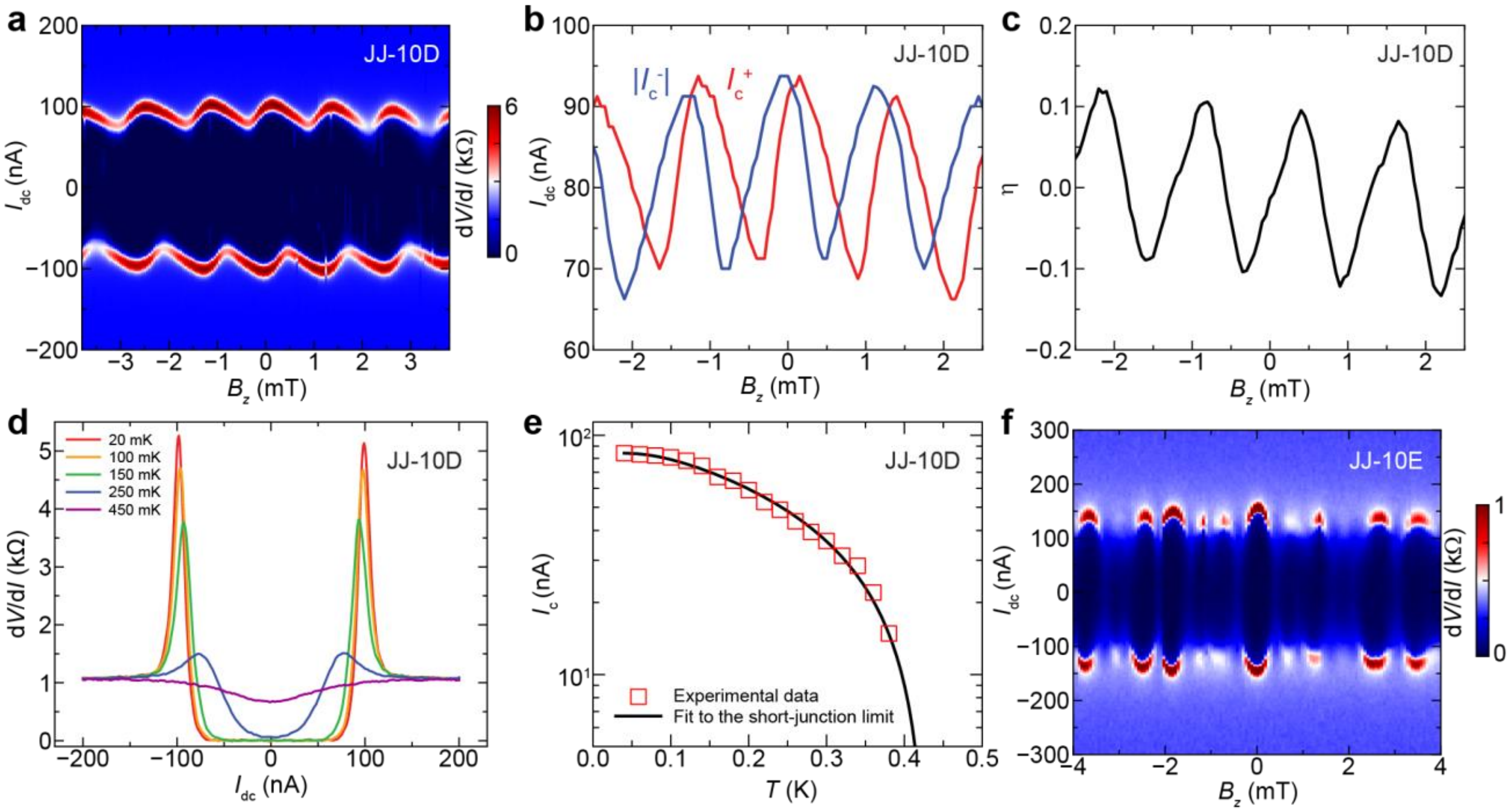

**Extended Data Fig. 8| Edge-confined supercurrent in the two JJ-10 devices with different $L$ and $W$ (JJ-10D and JJ-10E).** **a,** Color plot of $dV/dI$ as a function of $I_{dc}$ and $B_z$ for JJ-10D, with $W$ = 2 μm and $L$ = 200 nm. **b,** $B_z$ dependence of $I_c^+$ (red) and $|I_c^-|$ (blue) for JJ-10D. **c,** $B_z$ dependence of the Josephson diode efficiency η for JJ-10D. **d,** $I_{dc}$-dependent $dV/dI$ curves measured at different $T$ for JJ-10D. **e,** $T$ dependence of $I_c$ for JJ-10D. The black curve is a fit to Eq. 1 in the main text, yielding a transmission coefficient $\tau = 0.965 \pm 0.005$. **f,** Color plot of $dV/dI$ as a function of $I_{dc}$ and $B_z$ for JJ-10E, with $W$ = 4 μm and $L$ = 100 nm.

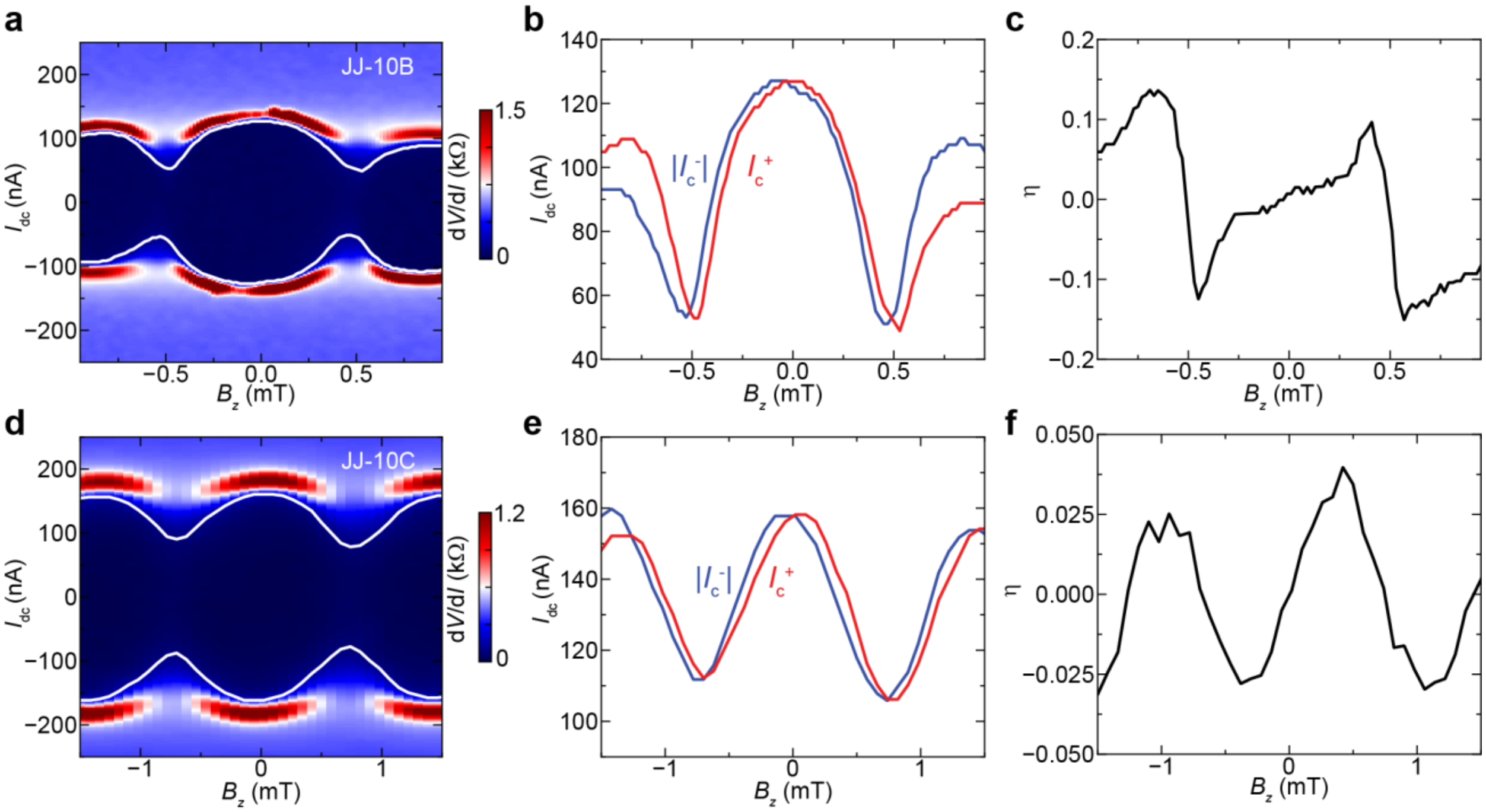

**Extended Data Fig. 9| Skewed CPR and JDE in JJ-10B and JJ-10C. a,** Color plot of $dV/dI$ as a function of $I_{dc}$ and $B_z$ for JJ-10B. The extracted $I_c$ values are highlighted by white lines. **b,** $B_z$ dependence of $I_c^+$ (red) and $|I_c^-|$ (blue) for JJ-10B. **c,** $B_z$ dependence of the Josephson diode efficiency $\eta$ for JJ-10B. **d-f,** Same as (**a-c**), but for JJ-10C.

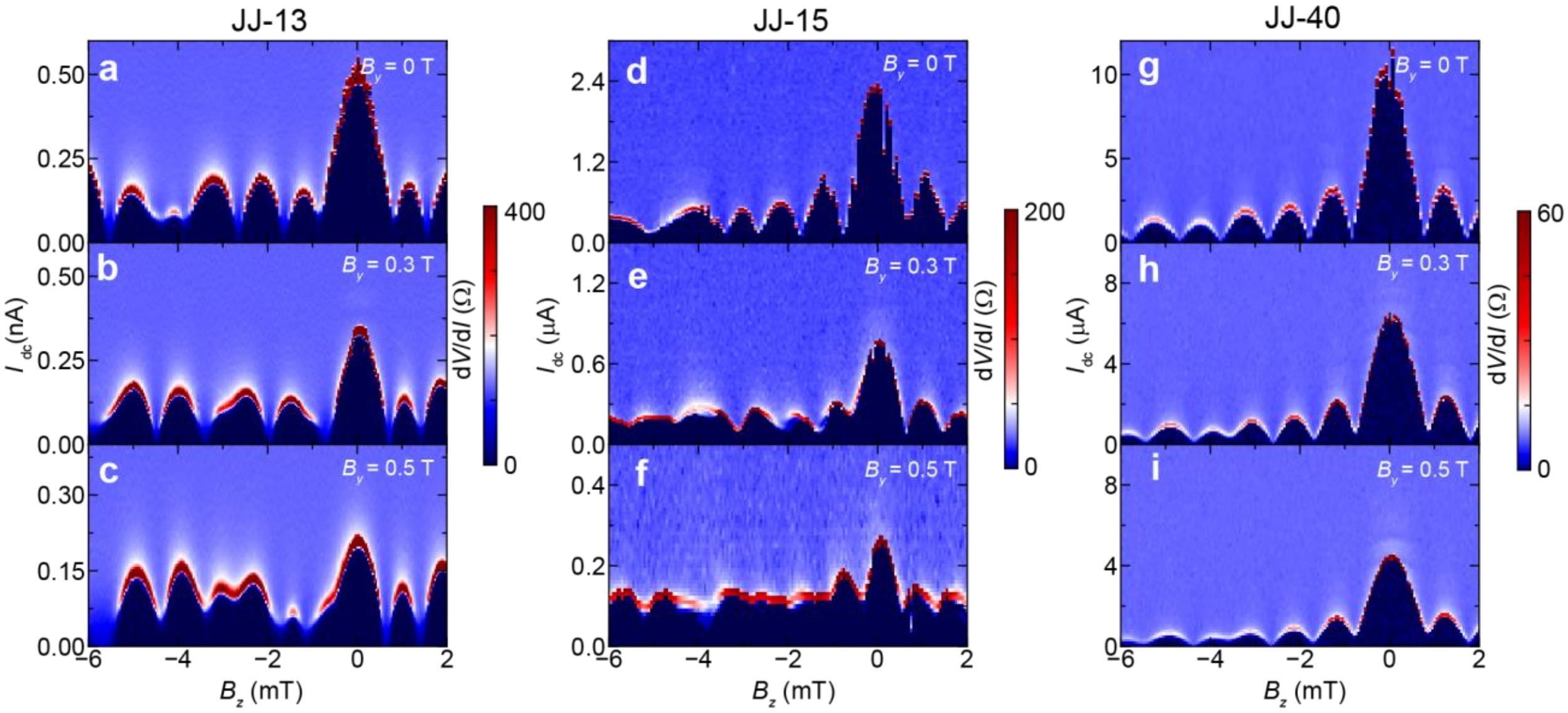

**Extended Data Fig. 10| Supercurrent under in-plane magnetic fields in JJ-13, JJ-15, and JJ-40.** **a-c,** Color map of $\mathrm{d}V/\mathrm{d}I$ as a function of $I_{\mathrm{dc}}$ and $B_z$ for JJ-13 at in-plane magnetic fields of $B_y$ = 0 T (**a**), 0.3 T (**b**), and 0.5 T (**c**). **d-f,** Same as (**a-c**), but for JJ-15. **g-i,** Same as (**a-c**), but for JJ-40.